\documentclass[12pt,english]{article}
\usepackage[T1]{fontenc}
\usepackage[latin9]{inputenc}
\usepackage[letterpaper]{geometry}
\usepackage[active]{srcltx}
\usepackage{array}
\usepackage{rotating}
\usepackage{url}
\usepackage{multirow}
\usepackage{amsthm}
\usepackage{amsmath}
\usepackage{amssymb}
\usepackage{graphicx}
\usepackage{setspace}
\usepackage{fancybox,ascmac}
\usepackage{diagbox}
\usepackage{pifont}
\usepackage{enumitem}

\newcommand{\paretocell}[2]{%
  \multicolumn{1}{l|}{%
    \textcircled{\scriptsize $#1$}\hspace{0.7em}
    \begin{tabular}[t]{@{}l@{}}#2\end{tabular}%
  }%
}

\usepackage[authoryear]{natbib}
\PassOptionsToPackage{normalem}{ulem}
\usepackage{ulem}
\makeatletter

  \theoremstyle{remark}
  
  \theoremstyle{plain}
  
  \theoremstyle{definition}
  \newtheorem{defn}{\protect\definitionname}
  \theoremstyle{definition}
  \newtheorem{example}{\protect\examplename}

  \theoremstyle{plain}

  \theoremstyle{plain}

  \theoremstyle{plain}
  \newtheorem{thm}{\protect\theoremname}

  \theoremstyle{plain}
  \newtheorem{lem}{\protect\lemmaname}

  \theoremstyle{plain}

  \theoremstyle{plain}
  \newtheorem{fact}{\protect\factname}

\usepackage{amsfonts}\usepackage{multicol}

\makeatother

\usepackage{babel}
  \providecommand{\conditionname}{Condition}
  \providecommand{\assumptionname}{Assumption}
  \providecommand{\definitionname}{Definition}
  \providecommand{\examplename}{Example}
  \providecommand{\lemmaname}{Lemma}
  \providecommand{\propositionname}{Proposition}
  \providecommand{\remarkname}{Remark}
  \providecommand{\theoremname}{Theorem}
  \providecommand{\corollaryname}{Corollary}
  \providecommand{\factname}{Fact}

\begin{document}
\title{Betweenness-based comparability and dictatorship: Two-agent case \thanks{I gratefully acknowledge JSPS KAKENHI Grant Number 22K13359. All remaining errors are my own.
}}

\author{Hidekazu Anno \thanks{School of Commerce, Meiji University,
1-1 Kanda-Surugadai, Chiyoda-ku, Tokyo 101-8301, Japan; e-mail: anno@meiji.ac.jp} }
\maketitle
\begin{abstract}

We study preference aggregation when agents compare social orderings based on betweenness \citep{grandmont:78}. Our main theorem establishes that a comparability condition combined with unanimity implies dictatorship when the number of agents is two.

\noindent \textit{Journal of Economic Literature} Classification Numbers: D71.

\end{abstract}

%%%%%%%%%%%%%%%%%%%%%%%%%%%%%%%%%%%%%%%%%%%%%%%%%%%%%%%%%%%%%%%%%%%%%%%%%%%%%%%%%%%%%%%%%%%%%%%%%%%%%%%%%%%%%%%%%%%%%%%%%%%%%%%%%%%%%%%%%%%%%%%%%%%%%%%%%%%%%%%%%%%%%%%%%%%%%%%%%%%%%%%%%%%%%%%%%%%%%%%%%%%%%%%%%%%%%%%%%%%%%%%%%%%%%%%%%%%%%%%%%%%%%%%%%%%%%%%%%%%%%%%%%%%%%%%%%%%%%%%%%%%%%%%%%%%%%%%%%%%%%%%%%%%%%%%%%%%%%%%%%%%%%%%%%%%%%%%%%%%%%%%%%%%%%%%%%%%%%%%%%%%%%%%%%%%%%%%%%%%%%%%%%%%%%%%%%%%%%%%%%%%%%%%%%%%%%%%%%%%%%%%%%%%%%%%%%%%%%%%%%%%%%%%%%%%%%%%%%%%%%%%%%%%%%%%%%%%%%%%%%%%%%%%%%%%%%%%%%%%%%%%%%%%%%%%%%%%%%%%%%%%%%%%%%%%%%%%%%%%%%%%%%%%%%%%%%%%%%%%%%%%%%%%%%%%%%%%%%%%%%%%%%%%%%%%%%%%%%%%%%%%%%%%%%%%%%%%%%%%%%%%%%%%%%%%%%%%%%%%%%%%%%%%%%%%%%%%%%%%%%%%%%%%%%%%%%%%%%%%%%%%%%%%%%%%%%%%%%%%%%%%%%%%%%%%%%%%%%%%%%%%%%%%%%%%%%%%%%%%%%%%%%%%%%%%%%%%%%%%%%%%%%%%%%%%%%%%%%%%%%%%%%%%%%%%%%%%%%%%%%%%%%%%%%%%%%%%%%%%%%%%%%%%%%%%%%%%%%%%%%%%%%%%%%%%%%%%%%%%%%%%%%%%%%%%%%%%%%%%%%%%%%%%%%%%%%%%%%%%%%%%%%%%%%%%%%%%%%%%%%%%%%%%%%%%%%%%%%%%%%%%%%%%%%%%%%%%%%%%%%%%%%%%%%%%%%%%%%%%%%%%%%%%%%%%%%%%%%%%%%%%%%%%%%%%%%%%%%%%%%%%%%%%%%%%%%%%%%%%%%%%%%%%%%%%%%%%%%%%%%%%%%%%%%%%%%%%%%%%%%%%%%%%%%%%%%%%%%%%%%%%%%%%%%%%%%%%%%%%%%%%%%%%%%%%%%%%%%%%%%%%%%%%%%%%%%%%%%%%%%%%%%%%%%%%%%%%%%%%%%%%%%%%%%%%%%%%%%%%%%%%%%%%%%%%%%%%%%%%%%%%%%%%%%%%%%%%%%%%%%%%%%%%%%%%%%%%%%%%%%%%%%%%%%%%%%%%%%%%%%%%%%%%%%%%%%%%%%%%%%%%%%%%%%%%%%%%%%%%%%%%%%%%%%%%%%%%%%%%%%%%%%%%%%%%%%%%%%%%%%%%%%%%%%%%%%%%%%%%%%%%%%%%%%%%%%%%%%%%%%%%%%%%%%%%%%%%%%%%%%%%%%%%%

\section{Introduction\label{sec:intro}}

%%%%%%%%%%%%%%%%%%%%%%%%%%%%%%%%%%%%%%%%%%%%%%%%%%%%%%%%%%%%%%%%%%%%%%%%%%%%%%%%%%%%%%%%%%%%%%%%%%%%%%%%%%%%%%%%%%%%%%%%%%%%%%%%%%%%%%%%%%%%%%%%%%%%%%%%%%%%%%%%%%%%%%%%%%%%%%%%%%%%%%%%%%%%%%%%%%%%%%%%%%%%%%%%%%%%%%%%%%%%%%%%%%%%%%%%%%%%%%%%%%%%%%%%%%%%%%%%%%%%%%%%%%%%%%%%%%%%%%%%%%%%%%%%%%%%%%%%%%%%%%%%%%%%%%%%%%%%%%%%%%%%%%%%%%%%%%%%%%%%%%%%%%%%%%%%%%%%%%%%%%%%%%%%%%%%%%%%%%%%%%%%%%%%%%%%%%%%%%%%%%%%%%%%%%%%%%%%%%%%%%%%%%%%%%%%%%%%%%%%%%%%%%%%%%%%%%%%%%%%%%%%%%%%%%%%%%%%%%%%%%%%%%%%%%%%%%%%%%%%%%%%%%%%%%%%%%%%%%%%%%%%%%%%%%%%%%%%%%%%%%%%%%%%%%%%%%%%%%%%%%%%%%%%%%%%%%%%%%%%%%%%%%%%%%%%%%%%%%%%%%%%%%%%%%%%%%%%%%%%%%%%%%%%%%%%%%%%%%%%%%%%%%%%%%%%%%%%%%%%%%%%%%%%%%%%%%%%%%%%%%%%%%%%%%%%%%%%%%%%%%%%%%%%%%%%%%%%%%%%%%%%%%%%%%%%%%%%%%%%%%%%%%%%%%%%%%%%%%%%%%%%%%%%%%%%%%%%%%%%%%%%%%%%%%%%%%%%%%%%%%%%%%%%%%%%%%%%%%%%%%%%%%%%%%%%%%%%%%%%%%%%%%%%%%%%%%%%%%%%%%%%%%%%%%%%%%%%%%%%%%%%%%%%%%%%%%%%%%%%%%%%%%%%%%%%%%%%%%%%%%%%%%%%%%%%%%%%%%%%%%%%%%%%%%%%%%%%%%%%%%%%%%%%%%%%%%%%%%%%%%%%%%%%%%%%%%%%%%%%%%%%%%%%%%%%%%%%%%%%%%%%%%%%%%%%%%%%%%%%%%%%%%%%%%%%%%%%%%%%%%%%%%%%%%%%%%%%%%%%%%%%%%%%%%%%%%%%%%%%%%%%%%%%%%%%%%%%%%%%%%%%%%%%%%%%%%%%%%%%%%%%%%%%%%%%%%%%%%%%%%%%%%%%%%%%%%%%%%%%%%%%%%%%%%%%%%%%%%%%%%%%%%%%%%%%%%%%%%%%%%%%%%%%%%%%%%%%%%%%%%%%%%%%%%%%%%%%%%%%%%%%%%%%%%%%%%%%%%%%%%%%%%%%%%%%%%%%%%%%%%%%%%%%%%%%%%%%%%%%%%%%%%%%%%%%%%%%%%%%%%%%%%%%%%%%%%%%%%%%%%%%%%%%%%%%%%%%%%%%%%%%%%%%%%%%%%%%%%%%%%%%%%%%%%%%%%%%%%%%%%%%%%%%

Preference aggregation, a central concern of social choice theory \citep{arrow:63}, involves designing a social welfare function (SWF) that assigns a social ordering to each profile of reported preferences over alternatives. Since agents' preferences over alternatives cannot directly compare social orderings, such comparisons require extending their preferences to social orderings. Betweenness \citep{grandmont:78} provides a natural and conservative way of such comparisons. Roughly speaking, a social ordering $\succeq$ is between an agent $i$'s preference relation $R_i$ and another social ordering $\succeq'$ if $\succeq$ preserves every pairwise comparison on which $R_i$ and $\succeq'$ agree. We adopt the extension used by \citet{bossert/sprumont:14} for strategy-proof aggregation.\footnote{Alternatively, an agent may rank social orderings by Kemeny distance, favoring those that disagree with their own preferences on fewer ordered pairs \citep{bossert/storcken:92}. \citet{laffond/laine:00} characterize top- and bottom-lexicographic extensions. \citet{kikuchi:16} compares these and two further lexicographic extensions with the Kemeny rule.} This extension captures unambiguous dominance: one social ordering is weakly preferred to another if and only if its top choice is weakly preferred to the other's in every nonempty subset \citep{bossert/sprumont:14}.

We study betweenness-based comparability (COM), which requires the outcomes of an SWF before and after any unilateral deviation to be comparable under the deviating agent's preferences. COM (i) enables an agent to assess each unilateral report change, facilitating a rational choice among possible reports, and (ii) captures the aforementioned unambiguous dominance between social orderings under unilateral report changes.\footnote{COM exactly captures the gap between the two natural formulations of betweenness-based strategy-proofness: the weak version rules out strictly profitable misreports, whereas the strong version requires the outcome under truth-telling to weakly dominate that under every misreport.}

Unanimity (U), a weak efficiency condition, requires an SWF to select the common preference relation whenever all reports coincide. Our main theorem establishes that COM and U imply dictatorship when $n=2$. \medskip

\noindent \textbf{Related literature.} \citet{bossert/sprumont:14} identify three classes of SWFs satisfying betweenness-based strategy-proofness. \citet{sato:15} derives Arrow's independence of irrelevant alternatives (IIA) from bounded response---at most one adjacent social swap for each adjacent individual swap---and any of several nonmanipulability conditions. \citet{muto/sato:16} show that bounded response and Pareto efficiency imply dictatorship with at least four alternatives. \citet{athanasoglou:16} introduces K-strategyproofness and K-efficiency, Kemeny-based strengthenings of their betweenness counterparts, and applies them to the SWFs in \citet{bossert/sprumont:14}. The companion paper \citep{anno:26} derives IIA from a stronger comparability condition; here COM and U imply dictatorship when $n=2$. \medskip

Sections~\ref{section:model}--\ref{sec:conclusion} present the model, main result, and conclusion, respectively. Appendices~\ref{subsection:appendixA}--\ref{subsection:appendixC} provide the proof of the main theorem, comparisons between COM and other axioms, and an example of SWF in the three-agent case.

%%%%%%%%%%%%%%%%%%%%%%%%%%%%%%%%%%%%%%%%%%%%%%%%%%%%%%%%%%%%%%%%%%%%%%%%%%%%%%%%%%%%%%%%%%%%%%%%%%%%%%%%%%%%%%%%%%%%%%%%%%%%%%%%%%%%%%%%%%%%%%%%%%%%%%%%%%%%%%%%%%%%%%%%%%%%%%%%%%%%%%%%%%%%%%%%%%%%%%%%%%%%%%%%%%%%%%%%%%%%%%%%%%%%%%%%%%%%%%%%%%%%%%%%%%%%%%%%%%%%%%%%%%%%%%%%%%%%%%%%%%%%%%%%%%%%%%%%%%%%%%%%%%%%%%%%%%%%%%%%%%%%%%%%%%%%%%%%%%%%%%%%%%%%%%%%%%%%%%%%%%%%%%%%%%%%%%%%%%%%%%%%%%%%%%%%%%%%%%%%%%%%%%%%%%%%%%%%%%%%%%%%%%%%%%%%%%%%%%%%%%%%%%%%%%%%%%%%%%%%%%%%%%%%%%%%%%%%%%%%%%%%%%%%%%%%%%%%%%%%%%%%%%%%%%%%%%%%%%%%%%%%%%%%%%%%%%%%%%%%%%%%%%%%%%%%%%%%%%%%%%%%%%%%%%%%%%%%%%%%%%%%%%%%%%%%%%%%%%%%%%%%%%%%%%%%%%%%%%%%%%%%%%%%%%%%%%%%%%%%%%%%%%%%%%%%%%%%%%%%%%%%%%%%%%%%%%%%%%%%%%%%%%%%%%%%%%%%%%%%%%%%%%%%%%%%%%%%%%%%%%%%%%%%%%%%%%%%%%%%%%%%%%%%%%%%%%%%%%%%%%%%%%%%%%%%%%%%%%%%%%%%%%%%%%%%%%%%%%%%%%%%%%%%%%%%%%%%%%%%%%%%%%%%%%%%%%%%%%%%%%%%%%%%%%%%%%%%%%%%%%%%%%%%%%%%%%%%%%%%%%%%%%%%%%%%%%%%%%%%%%%%%%%%%%%%%%%%%%%%%%%%%%%%%%%%%%%%%%%%%%%%%%%%%%%%%%%%%%%%%%%%%%%%%%%%%%%%%%%%%%%%%%%%%%%%%%%%%%%%%%%%%%%%%%%%%%%%%%%%%%%%%%%%%%%%%%%%%%%%%%%%%%%%%%%%%%%%%%%%%%%%%%%%%%%%%%%%%%%%%%%%%%%%%%%%%%%%%%%%%%%%%%%%%%%%%%%%%%%%%%%%%%%%%%%%%%%%%%%%%%%%%%%%%%%%%%%%%%%%%%%%%%%%%%%%%%%%%%%%%%%%%%%%%%%%%%%%%%%%%%%%%%%%%%%%%%%%%%%%%%%%%%%%%%%%%%%%%%%%%%%%%%%%%%%%%%%%%%%%%%%%%%%%%%%%%%%%%%%%%%%%%%%%%%%%%%%%%%%%%%%%%%%%%%%%%%%%%%%%%%%%%%%%%%%%%%%%%%%%%%%%%%%%%%%%%%%%%%%%%%%%%%%%%%%%%%%%%%%%%%%%%%%%%%%%%%%%%%%%%%%%%%%%%%%%%%%%%%%%%%%%%%%%

\section{Model\label{section:model}}

Let $N:=\{1, \ldots, n\}$ be the set of agents. We assume that $n=2$ except in Appendix~\ref{subsection:appendixC}. Let $X$ be the set of alternatives with $3 \leq |X| < +\infty$. Let $\mathcal{P}$ be the set of complete, transitive and anti-symmetric binary relations on $X$.\footnote{A binary relation $R_i$ on $X$ is complete \textit{if} for any $x,y \in X$, $x\mathrel{R_i}y$ or $y\mathrel{R_i}x$; transitive \textit{if} for any $x,y,z \in X$, $x\mathrel{R_i}y$ and $y\mathrel{R_i}z$ imply $x\mathrel{R_i}z$; anti-symmetric \textit{if} for any $x,y \in X$, $x\mathrel{R_i}y$ and $y\mathrel{R_i}x$ imply $x=y$.} We denote agent $i$'s preferences by symbols such as $R_i$, $R'_i$, and $R''_i$, and social orderings by symbols such as $\succeq$, $\succeq'$, and $\succeq^{\ast}$. Let $P_i$ (resp. $\succ$) denote the asymmetric part of $R_i \in \mathcal{P}$ (resp. ${\succeq} \in \mathcal{P}$). For $R_i \in \mathcal{P}$, its inverse $R_i^{-1}$ is defined by $x \mathrel{R_i^{-1}} y$ \textit{if and only if} $y \mathrel{R_i} x$, for all $x,y \in X$. Each element $R = (R_1, \ldots, R_n) \in \mathcal{P}^N$ is called a profile. For each profile $R \in \mathcal{P}^N$ and each $R'_i \in \mathcal{P}$, let $(R'_i, R_{-i})$ be the profile obtained from $R$ by replacing $R_i$ with $R'_i$.

\begin{defn}[Betweenness: \citealp{grandmont:78}] 
For any $R_i, R'_i, R''_i \in \mathcal{P}$, the preference relation $R_i$ is between $R'_i$ and $R''_i$ \textit{if} for any $x,y \in X$, $x \mathrel{P'_i} y$ and $x \mathrel{P''_i} y$ imply $x \mathrel{P_i} y$. Let $\left[ R'_i, R''_i \right]$ be the set of preference relations in $\mathcal{P}$ between $R'_i$ and $R''_i$. \end{defn}

Let $R_i \in \mathcal{P}$. Based on the betweenness, we define agent~$i$'s extended preference relation $\overline{R}_i$ on $\mathcal{P}$ as follows: for all ${\succeq}, {\succeq'} \in \mathcal{P}$, ${\succeq} \mathrel{\overline{R}_i} {\succeq'}$ \textit{if and only if} ${\succeq} \in \left[R_i, {\succeq'}\right]$. The extension $\overline{R}_i$ is reflexive, transitive, and anti-symmetric, but not complete.

\begin{figure}
\begin{centering}
\includegraphics[width=7cm]{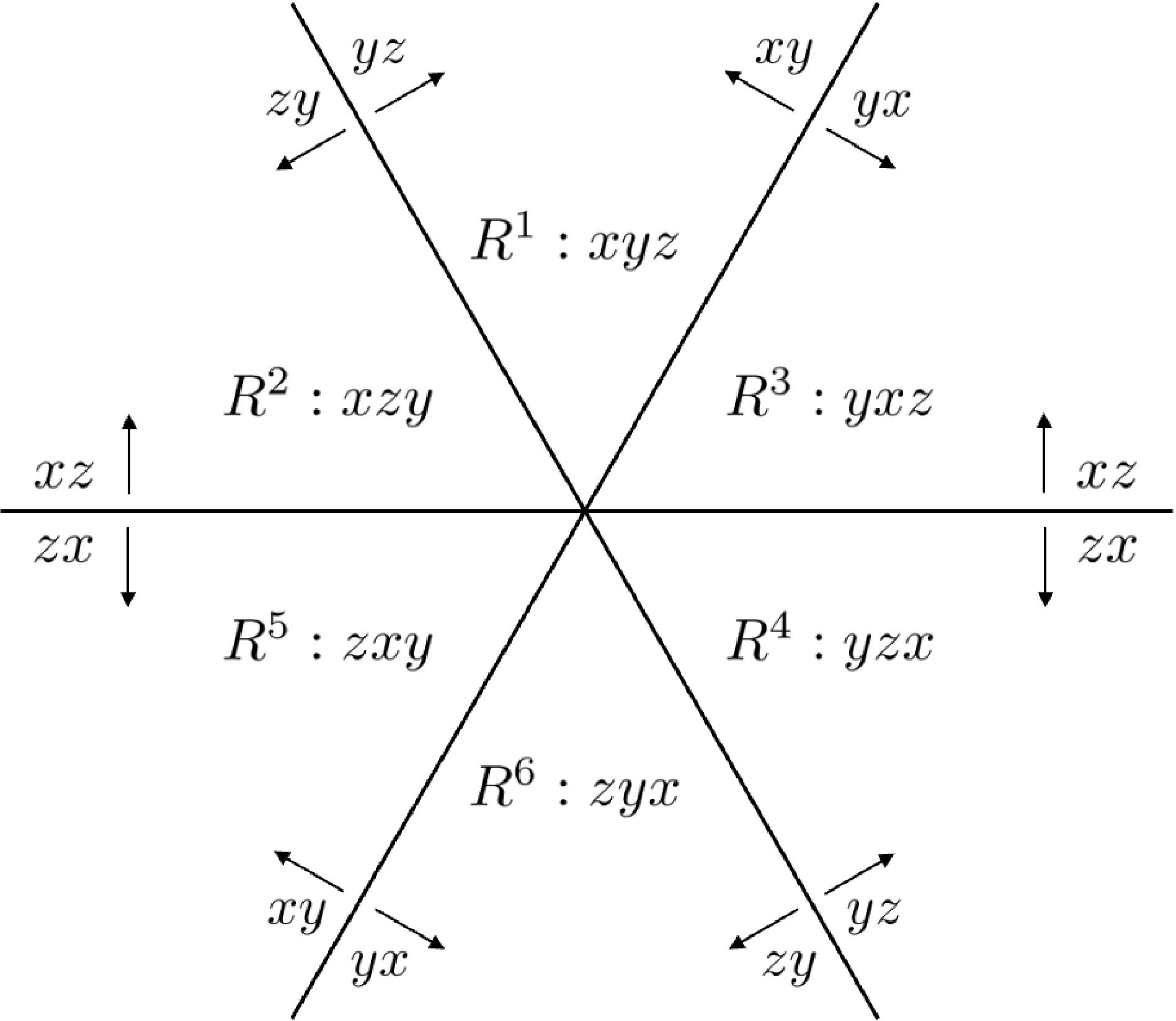} 
\protect\caption{The set of preference relations $\mathcal{P}$ when $|X|=3$. The notation $R^k: abc$ denotes the ordering $a\mathrel{P^k}b\mathrel{P^k}c$.\label{fig:1}}
\par\end{centering}\medskip
\end{figure}

\begin{example}
Let $X=\{x,y,z\}$. In this case, $\mathcal{P}$ consists of the six preference relations $R^1, \ldots, R^6$ shown in Figure~\ref{fig:1}. For any $R_i,R'_i \in \mathcal{P}$, the interval $[R_i,R'_i]$ consists of all preference relations lying on shortest paths between $R_i$ and $R'_i$. That is, for distinct endpoints, the interval consists of the preference relations on the shorter of the clockwise and counterclockwise paths, or on both if they have equal length. For example, the intervals from $R^1$ to the other five preference relations are $[R^1,R^2]=\{R^1,R^2\}, [R^1,R^3]=\{R^1,R^3\}, [R^1,R^4]=\{R^1,R^3,R^4\}, [R^1,R^5]=\{R^1,R^2,R^5\}$, and $[R^1,R^6]=\mathcal{P}$.

To characterize incomparability under $\overline{R_i}$, consider the clockwise and counterclockwise paths from $R_i$ to $R_i^{-1}$ in Figure~\ref{fig:1}. Excluding their common endpoints, every preference relation on one path is incomparable with every preference relation on the other under $\overline{R}_i$. For example, every element of $\{R^2,R^5\}$ is incomparable with every element of $\{R^3,R^4\}$ under $\overline{R}^1$. \hfill$\diamondsuit$
\end{example}

A social welfare function (SWF) is a function $\varphi:\mathcal{P}^N \rightarrow \mathcal{P}$. An agent $i \in N$ is a \textbf{dictator} of $\varphi$ \textit{if} $\varphi(R) = R_i$ for every $R \in \mathcal{P}^N$; an SWF is \textbf{dictatorial} \textit{if} it has a dictator.

%%%%%%%%%%%%%%%%%%%%%%%%%%%%%%%%%%%%%%%%%%%%%%%%%%%%%%%%%%%%%%%%%%%%%%%%%%%%%%%%%%%%%%%%%%%%%%%%%%%%%%%%%%%%%%%%%%%%%%%%%%%%%%%%%%%%%%%%%%%%%%%%%%%%%%%%%%%%%%%%%%%%%%%%%%%%%%%%%%%%%%%%%%%%%%%%%%%%%%%%%%%%%%%%%%%%%%%%%%%%%%%%%%%%%%%%%%%%%%%%%%%%%%%%%%%%%%%%%%%%%%%%%%%%%%%%%%%%%%%%%%%%%%%%%%%%%%%%%%%%%%%%%%%%%%%%%%%%%%%%%%%%%%%%%%%%%%%%%%%%%%%%%%%%%%%%%%%%%%%%%%%%%%%%%%%%%%%%%%%%%%%%%%%%%%%%%%%%%%%%%%%%%%%%%%%%%%%%%%%%%%%%%%%%%%%%%%%%%%%%%%%%%%%%%%%%%%%%%%%%%%%%%%%%%%%%%%%%%%%%%%%%%%%%%%%%%%%%%%%%%%%%%%%%%%%%%%%%%%%%%%%%%%%%%%%%%%%%%%%%%%%%%%%%%%%%%%%%%%%%%%%%%%%%%%%%%%%%%%%%%%%%%%%%%%%%%%%%%%%%%%%%%%%%%%%%%%%%%%%%%%%%%%%%%%%%%%%%%%%%%%%%%%%%%%%%%%%%%%%%%%%%%%%%%%%%%%%%%%%%%%%%%%%%%%%%%%%%%%%%%%%%%%%%%%%%%%%%%%%%%%%%%%%%%%%%%%%%%%%%%%%%%%%%%%%%%%%%%%%%%%%%%%%%%%%%%%%%%%%%%%%%%%%%%%%%%%%%%%%%%%%%%%%%%%%%%%%%%%%%%%%%%%%%%%%%%%%%%%%%%%%%%%%%%%%%%%%%%%%%%%%%%%%%%%%%%%%%%%%%%%%%%%%%%%%%%%%%%%%%%%%%%%%%%%%%%%%%%%%%%%%%%%%%%%%%%%%%%%%%%%%%%%%%%%%%%%%%%%%%%%%%%%%%%%%%%%%%%%%%%%%%%%%%%%%%%%%%%%%%%%%%%%%%%%%%%%%%%%%%%%%%%%%%%%%%%%%%%%%%%%%%%%%%%%%%%%%%%%%%%%%%%%%%%%%%%%%%%%%%%%%%%%%%%%%%%%%%%%%%%%%%%%%%%%%%%%%%%%%%%%%%%%%%%%%%%%%%%%%%%%%%%%%%%%%%%%%%%%%%%%%%%%%%%%%%%%%%%%%%%%%%%%%%%%%%%%%%%%%%%%%%%%%%%%%%%%%%%%%%%%%%%%%%%%%%%%%%%%%%%%%%%%%%%%%%%%%%%%%%%%%%%%%%%%%%%%%%%%%%%%%%%%%%%%%%%%%%%%%%%%%%%%%%%%%%%%%%%%%%%%%%%%%%%%%%%%%%%%%%%%%%%%%%%%%%%%%%%%%%%%%%%%%%%%%%%%%%%%%%%%%%%%%%%%%%%%%%%%%%%%%%%%%%%%%%%%%%%%%%%%%%%%%%

\section{Main Result\label{sec:results}}

%%%%%%%%%%%%%%%%%%%%%%%%%%%%%%%%%%%%%%%%%%%%%%%%%%%%%%%%%%%%%%%%%%%%%%%%%%%%%%%%%%%%%%%%%%%%%%%%%%%%%%%%%%%%%%%%%%%%%%%

%We study the joint implications of betweenness-based comparability and unanimity, a weak efficiency condition. \medskip

The main focus of this paper is to investigate the joint implication of betweenness-based comparability and unanimity, a weak efficiency condition. \medskip

\noindent\textbf{Comparability (COM)}: For any $i \in N$, any $R_{-i} \in \mathcal{P}^{N \backslash \{i\}}$ and any $R_i, R'_i \in \mathcal{P}$, $\varphi(R_i, R_{-i}) \mathrel{\overline{R}_i} \varphi(R'_i, R_{-i}) \text{ or } \varphi(R'_i, R_{-i}) \mathrel{\overline{R}_i} \varphi(R_i, R_{-i})$. \medskip

\noindent\textbf{Unanimity (U)}: For any $R \in \mathcal{P}^{N}$, if $R_1=\ldots=R_n$, then $\varphi(R) =R_1$. \medskip

\begin{thm}\label{thm:1}
Suppose that $n=2$. If $\varphi$ satisfies COM and U, then it is dictatorial. 
\end{thm}

%%%%%%%%%%%%%%%%%%%%%%%%%%%%%%%%%%%%%%%%%%%%%%%%%%%%%%%%%%%%%%%%%%%%%%%%%%%%%%%%%%%%%%%%%%%%%%%%%%%%%%%%%%%%%%%%%%%%%%%%%%%%%%%%%%%%%%%%%%%%%%%%%%%%%%%%%%%%%%%%%%%%%%%%%%%%%%%%%%%%%%%%%%%%%%%%%%%%%%%%%%%%%%%%%%%%%%%%%%%%%%%%%%%%%%%%%%%%%%%%%%%%%%%%%%%%%%%%%%%%%%%%%%%%%%%%%%%%%%%%%%%%%%%%%%%%%%%%%%%%%%%%%%%%%%%%%%%%%%%%%%%%%%%%%%%%%%%%%%%%%%%%%%%%%%%%%%%%%%%%%%%%%%%%%%%%%%%%%%%%%%%%%%%%%%%%%%%%%%%%%%%%%%%%%%%%%%%%%%%%%%%%%%%%%%%%%%%%%%%%%%%%%%%%%%%%%%%%%%%%%%%%%%%%%%%%%%%%%%%%%%%%%%%%%%%%%%%%%%%%%%%%%%%%%%%%%%%%%%%%%%%%%%%%%%%%%%%%%%%%%%%%%%%%%%%%%%%%%%%%%%%%%%%%%%%%%%%%%%%%%%%%%%%%%%%%%%%%%%%%%%%%%%%%%%%%%%%%%%%%%%%%%%%%%%%%%%%%%%%%%%%%%%%%%%%%%%%%%%%%%%%%%%%%%%%%%%%%%%%%%%%%%%%%%%%%%%%%%%%%%%%%%%%%%%%%%%%%%%%%%%%%%%%%%%%%%%%%%%%%%%%%%%%%%%%%%%%%%%%%%%%%%%%%%%%%%%%%%%%%%%%%%%%%%%%%%%%%%%%%%%%%%%%%%%%%%%%%%%%%%%%%%%%%%%%%%%%%%%%%%%%%%%%%%%%%%%%%%%%%%%%%%%%%%%%%%%%%%%%%%%%%%%%%%%%%%%%%%%%%%%%%%%%%%%%%%%%%%%%%%%%%%%%%%%%%%%%%%%%%%%%%%%%%%%%%%%%%%%%%%%%%%%%%%%%%%%%%%%%%%%%%%%%%%%%%%%%%%%%%%%%%%%%%%%%%%%%%%%%%%%%%%%%%%%%%%%%%%%%%%%%%%%%%%%%%%%%%%%%%%%%%%%%%%%%%%%%%%%%%%%%%%%%%%%%%%%%%%%%%%%%%%%%%%%%%%%%%%%%%%%%%%%%%%%%%%%%%%%%%%%%%%%%%%%%%%%%%%%%%%%%%%%%%%%%%%%%%%%%%%%%%%%%%%%%%%%%%%%%%%%%%%%%%%%%%%%%%%%%%%%%%%%%%%%%%%%%%%%%%%%%%%%%%%%%%%%%%%%%%%%%%%%%%%%%%%%%%%%%%%%%%%%%%%%%%%%%%%%%%%%%%%%%%%%%%%%%%%%%%%%%%%%%%%%%%%%%%%%%%%%%%%%%%%%%%%%%%%%%%%%%%%%%%%%%%%%%%%%%%%%%%%%%%%%%%%%%%%%%%%%%%%%%%%%%%%%%%%%%%%%%%%%%%

\section{Conclusion\label{sec:conclusion}}

%We have examined the implication of a betweenness-based comparability condition. Our main theorem establishes that, when there are two agents, every SWF satisfying COM and U is dictatorial. Computer-assisted analysis yields a counterexample to extending our theorem to three agents and three alternatives. Whether COM and weak Pareto imply dictatorship for arbitrary numbers of agents remains open.

Our main theorem establishes that COM and U imply dictatorship with two agents. Computer-assisted analysis yields a counterexample to extending this result to three agents and three alternatives. Whether COM and weak Pareto, a stronger efficiency axiom than U, imply dictatorship for arbitrary numbers of agents remains open.

%%%%%%%%%%%%%%%%%%%%%%%%%%%%%%%%%%%%%%%%%%%%%%%%%%%%%%%%%%%%%%%%%%%%%%%%%%%%%%%%%%%%%%%%%%%%%%%%%%%%%%%%%%%%%%%%%%%%%%%%%%%%%%%%%%%%%%%%%%%%%%%%%%%%%%%%%%%%%%%%%%%%%%%%%%%%%%%%%%%%%%%%%%%%%%%%%%%%%%%%%%%%%%%%%%%%%%%%%%%%%%%%%%%%%%%%%%%%%%%%%%%%%%%%%%%%%%%%%%%%%%%%%%%%%%%%%%%%%%%%%%%%%%%%%%%%%%%%%%%%%%%%%%%%%%%%%%%%%%%%%%%%%%%%%%%%%%%%%%%%%%%%%%%%%%%%%%%%%%%%%%%%%%%%%%%%%%%%%%%%%%%%%%%%%%%%%%%%%%%%%%%%%%%%%%%%%%%%%%%%%%%%%%%%%%%%%%%%%%%%%%%%%%%%%%%%%%%%%%%%%%%%%%%%%%%%%%%%%%%%%%%%%%%%%%%%%%%%%%%%%%%%%%%%%%%%%%%%%%%%%%%%%%%%%%%%%%%%%%%%%%%%%%%%%%%%%%%%%%%%%%%%%%%%%%%%%%%%%%%%%%%%%%%%%%%%%%%%%%%%%%%%%%%%%%%%%%%%%%%%%%%%%%%%%%%%%%%%%%%%%%%%%%%%%%%%%%%%%%%%%%%%%%%%%%%%%%%%%%%%%%%%%%%%%%%%%%%%%%%%%%%%%%%%%%%%%%%%%%%%%%%%%%%%%%%%%%%%%%%%%%%%%%%%%%%%%%%%%%%%%%%%%%%%%%%%%%%%%%%%%%%%%%%%%%%%%%%%%%%%%%%%%%%%%%%%%%%%%%%%%%%%%%%%%%%%%%%%%%%%%%%%%%%%%%%%%%%%%%%%%%%%%%%%%%%%%%%%%%%%%%%%%%%%%%%%%%%%%%%%%%%%%%%%%%%%%%%%%%%%%%%%%%%%%%%%%%%%%%%%%%%%%%%%%%%%%%%%%%%%%%%%%%%%%%%%%%%%%%%%%%%%%%%%%%%%%%%%%%%%%%%%%%%%%%%%%%%%%%%%%%%%%%%%%%%%%%%%%%%%%%%%%%%%%%%%%%%%%%%%%%%%%%%%%%%%%%%%%%%%%%%%%%%%%%%%%%%%%%%%%%%%%%%%%%%%%%%%%%%%%%%%%%%%%%%%%%%%%%%%%%%%%%%%%%%%%%%%%%%%%%%%%%%%%%%%%%%%%%%%%%%%%%%%%%%%%%%%%%%%%%%%%%%%%%%%%%%%%%%%%%%%%%%%%%%%%%%%%%%%%%%%%%%%%%%%%%%%%%%%%%%%%%%%%%%%%%%%%%%%%%%%%%%%%%%%%%%%%%%%%%%%%%%%%%%%%%%%%%%%%%%%%%%%%%%%%%%%%%%%%%%%%%%%%%%%%%%%%%%%%%%%%%%%%%%%%%%%%%%%%%%%%%%%%%%%%%%%%%%%%%%%%%%%%%%%%%%%%%%%%%%%%%%%

\appendix

\section*{Appendix A: Proof of Theorem~\ref{thm:1}}
\makeatletter
\def\@currentlabel{A}
\makeatother
\label{subsection:appendixA}

Throughout this appendix, we assume that $n=2$.

%%%%%%%%%%%%%%%%%%%%%%%%%%%%%%%%%%%%%%%%%%%%%%%%%%%%%%%%%%%%%%%%%%%%%%%%%%%%%%%%%%%%%%%%%%%%%%%%%%%%%%%%%%%%%%%%%%%%%%%%%%%%%%%%%%%%%%%%%%%%%%%%%%%%%%%%%%%%%%%%%%%%%%%%

An SWF $\varphi$ satisfies \textbf{weak Pareto (WP)} \textit{if}, for any $R \in \mathcal{P}^N$ and any $x,y \in X$, $x \mathrel{\succ} y$ whenever $x \mathrel{P_i} y$ for all $i \in N$, where ${\succeq} = \varphi(R)$.

\begin{lem}\label{lem:1}
If $\varphi$ satisfies COM and U, then $\varphi$ satisfies WP. 
\end{lem}
\begin{proof}
Suppose to the contrary that there exist $R \in \mathcal{P}^N$ and $x,y\in X$ such that $x\mathrel{P_1}y$, $x\mathrel{P_2}y$ and $y\mathrel{\succ}x$, where ${\succeq}:=\varphi(R)$. Under this assumption, we claim the following: $R_2 \in [R_1,\succeq]$ and $R_1 \in [R_2,\succeq]$.\footnote{\textit{Proof of Claim:} We only show the first part. The second part is proved analogously. Note that by U, $\varphi(R_2,R_2)=R_2$. Thus, since $\varphi$ satisfies COM, ${\succeq} \mathrel{\overline{R}_1} {R_2}$ or ${R_2} \mathrel{\overline{R}_1} {\succeq}$. Since ${\succeq} \mathrel{\overline{R}_1} {R_2}$ contradicts betweenness ($\because$ $y\mathrel{\succ}x$, $x\mathrel{P_1}y$ and $x\mathrel{P_2}y$), we have $R_2 \in [R_1,\succeq]$.}

Since $R_1 \not= R_2$, there exist $a,b \in X$ such that $R_1\big|_{\{a,b\}} \not= R_2\big|_{\{a,b\}}$. Without loss of generality, assume that $a\mathrel{\succ}b$. By the claim and betweenness, neither $[a\mathrel{P_1}b \text{ and } b\mathrel{P_2}a]$ nor $[b\mathrel{P_1}a \text{ and } a\mathrel{P_2}b]$ holds, a contradiction. 
\end{proof}

%%%%%%%%%%%%%%%%%%%%%%%%%%%%%%%%%%%%%%%%%%%%%%%%%%%%%%%%%%%%%%%%%%%%%%%%%%%%%%%%%%%%%%%%%%%%%%%%%%%%%%%%%%%%%%%%%%%%%%%%%%%%%%%%%%%%%%%%%%%%%%%%%%%%%%%%%%%%%%%%%%%%%%%%

\begin{lem}\label{lem:2}
Suppose that $\varphi$ satisfies COM and WP. Whenever the two agents' preference relations are inverses of one another, $\varphi$ selects one of these relations. 
\end{lem}
\begin{proof}
Suppose to the contrary that there exists $R \in \mathcal{P}^N$ such that $R_1 = R_2^{-1}$ and $\varphi(R) \not\in \{R_1,R_2\}$. Let ${\succeq} :=\varphi(R)$. Then, note that there exists $Y \subseteq X$ such that $|Y|=3$ and ${\succeq}\big|_{Y} \not\in \{{R_1}\big|_{Y}, {R_2}\big|_{Y}\}$.\footnote{\textit{Proof.} Suppose to the contrary that for every three-element subset $Y \subseteq X$, ${\succeq}\big|_{Y} \in \{{R_1}\big|_{Y}, {R_2}\big|_{Y}\}$. Assume, without loss of generality, that $x_1\mathrel{P_1}x_2\mathrel{P_1}\ldots\mathrel{P_1}x_{|X|}$. For each $k \in \{1,\ldots,|X|-2\}$, let $Y_k:=\{x_k,x_{k+1},x_{k+2}\}$. Since any two consecutive triples $Y_k$ and $Y_{k+1}$ share two alternatives, ${\succeq}\big|_{Y_k}$ and ${\succeq}\big|_{Y_{k+1}}$ share the same orientation. Thus, ${\succeq} = {R_1}$ or ${\succeq} = {R_2}$, a contradiction.} Let $Y:=\{x,y,z\}$. In Table~\ref{tab:proof_lem_1}, the preference relations $R_{\ast}^1, \ldots, R_{\ast}^6 \in \mathcal{P}$ (resp. $R_{\ast\ast}^1, \ldots, R_{\ast\ast}^6 \in \mathcal{P}$) are defined as follows: for all $\ell \in \{1, \ldots, 6\}$, obtain $R_{\ast}^{\ell}$ and $R_{\ast\ast}^{\ell}$ from $R_1$ and $R_2$, respectively, by permuting $x,y,z$ within their original rank positions as indicated in Table 1, leaving every other alternative in place. Assume, without loss of generality, that $R_2\big|_{Y}:xyz$. Then, $R_1=R^6_{\ast}$ and $R_2=R^1_{\ast\ast}$.

\begin{table}[!t]
\centering
\caption{Pareto sets on $Y$ \strut \label{tab:proof_lem_1}}
\begin{tabular}{|c|c|c|c|c|c|c|}
\hline
\diagbox[dir=NW]{Agent $1$}{Agent $2$}& $R_{\ast\ast}^1:xyz$                              &$R_{\ast\ast}^2:xzy$                 &$R_{\ast\ast}^3:yxz$ &$\cdots$&  $R_{\ast\ast}^6:zyx$ \\ \hline
 $R_{\ast}^1:xyz$                     &                                                   &                                     &                     &        &                       \\ \hline
 $\vdots$                             &                                                   &                                     &                     &        &                       \\ \hline
\raisebox{-\arraystretch\normalbaselineskip}{$R_{\ast}^4:yzx$} &\paretocell{2}{$xyz$\\$yxz$\\$yzx$}              &                                     &                     &        &                       \\ \hline
\raisebox{-\arraystretch\normalbaselineskip}{$R_{\ast}^5:zxy$} &\paretocell{3}{$xyz$\\$xzy$\\$zxy$}              &                                     &                     &        &                       \\ \hline
\raisebox{-\arraystretch\normalbaselineskip}{$R_{\ast}^6:zyx$} &\paretocell{1}{$xyz, yzx$\\$xzy,zxy$\\$yxz,zyx$} &\paretocell{5}{$xzy$\\$zxy$\\$zyx$}& \paretocell{4}{$yxz$\\$yzx$\\$zyx$}  &        &                       \\ \hline
\end{tabular}
\end{table}

For $m=1,\ldots,5$, let the circled number \textcircled{\footnotesize $m$} in Table~\ref{tab:proof_lem_1} denote the restriction to $Y$ of the social ordering selected by $\varphi$ at the corresponding profile. The orderings listed in the same cell are the possible values of \textcircled{\scriptsize $m$} allowed by WP. Since ${\succeq}\big|_{Y} \not\in \{{R_1}\big|_{Y}, {R_2}\big|_{Y}\}$, \textcircled{\scriptsize $1$} $\not= xyz$ and \textcircled{\scriptsize $1$} $\not= zyx$. In the sequel, we show that each of the four remaining cases leads to a contradiction.

	\begin{description}[leftmargin=1.5em]
	\item[\textbf{Case~1}]: \textcircled{\scriptsize $1$} $= zxy$, i.e., $\varphi(R^6_{\ast},R_2)\big|_{Y}=zxy$
	
	Note that \textcircled{\scriptsize $2$} $= yzx$ under the assumption of Case~1.\footnote{\textit{Proof}. Suppose to the contrary that \textcircled{\scriptsize $2$} $\not= yzx$. Then, by WP, \textcircled{\scriptsize $2$} $\in\{xyz, yxz\}$. Thus, we have $\varphi(R^4_{\ast},R_2)\big|_{Y} \in \{xyz, yxz\}$ and $\varphi(R^6_{\ast},R_2)\big|_{Y}=zxy$. However, these social orderings are incomparable under $\overline{R}^4_{\ast}$ (See Figure~\ref{fig:1}. From the standpoint of $R^4_{\ast}\big|_{Y}$, $\varphi(R^4_{\ast},R_2)\big|_{Y}$ lies on the counterclockwise side, while $\varphi(R^6_{\ast},R_2)\big|_{Y}$ does on the clockwise side), a contradiction.} Thus, we have $\varphi(R^4_{\ast},R_2)\big|_{Y} = yzx$ and $\varphi(R^6_{\ast},R_2)\big|_{Y}=zxy$. However, these social orderings are incomparable under $\overline{R}^6_{\ast}$ (See Figure~\ref{fig:1}. From the standpoint of $R^6_{\ast}\big|_{Y}$, $\varphi(R^4_{\ast},R_2)\big|_{Y}$ lies on the counterclockwise side, while $\varphi(R^6_{\ast},R_2)\big|_{Y}$ does on the clockwise side), a contradiction.
	\end{description}

	\begin{description}[leftmargin=1.5em]
	\item[\textbf{Case~2}]: \textcircled{\scriptsize $1$} $= yzx$
	
	Note that \textcircled{\scriptsize $3$} $= zxy$ under the assumption of Case~2. The same argument as in Case~1 leads to a contradiction. 
	\end{description}
	\begin{description}[leftmargin=1.5em]
	\item[\textbf{Case~3}]: \textcircled{\scriptsize $1$} $= xzy$, i.e., $\varphi(R_1, R^1_{\ast\ast})\big|_{Y}=xzy$
	
	Note that \textcircled{\scriptsize $4$} $= yxz$ under the assumption of Case~3.\footnote{\textit{Proof}. Suppose to the contrary that \textcircled{\scriptsize $4$} $\not= yxz$. Then, by WP, \textcircled{\scriptsize $4$} $\in\{yzx, zyx\}$. Thus, we have $\varphi(R_1,R^1_{\ast\ast})\big|_{Y}=xzy$ and $\varphi(R_1,R^3_{\ast\ast})\big|_{Y} \in \{yzx, zyx\}$. However, these social orderings are incomparable under $\overline{R}^3_{\ast\ast}$ (See Figure~\ref{fig:1}. From the standpoint of $R^3_{\ast\ast}\big|_{Y}$, $\varphi(R_1, R^1_{\ast\ast})\big|_{Y}$ lies on the counterclockwise side, while $\varphi(R_1, R^3_{\ast\ast})\big|_{Y}$ does on the clockwise side), a contradiction.} Thus, we have $\varphi(R_1, R^1_{\ast\ast})\big|_{Y} = xzy$ and $\varphi(R_1, R^3_{\ast\ast})\big|_{Y}=yxz$. However, these social orderings are incomparable under $\overline{R}^1_{\ast\ast}$ (See Figure~\ref{fig:1}. From the standpoint of $R^1_{\ast\ast}\big|_{Y}$, $\varphi(R_1, R^1_{\ast\ast})\big|_{Y}$ lies on the counterclockwise side, while $\varphi(R_1, R^3_{\ast\ast})\big|_{Y}$ does on the clockwise side), a contradiction.
	\end{description}
	\begin{description}[leftmargin=1.5em]
	\item[\textbf{Case~4}]: \textcircled{\scriptsize $1$} $= yxz$
	
	Note that \textcircled{\scriptsize $5$} $= xzy$ under the assumption of Case~4. The same argument as in Case~3 leads to a contradiction. \qedhere
	\end{description}
%All four remaining values of $\varphi(R_1,R_2)\big|_{Y}$ are ruled out, a contradiction. 
\end{proof}

%%%%%%%%%%%%%%%%%%%%%%%%%%%%%%%%%%%%%%%%%%%%%%%%%%%%%%%%%%%%%%%%%%%%%%%%%%%%%%%%%%%%%%%%%%%%%%%%%%%%%%%%%%%%%%%%%%%%%%%%%%%%%%%%%%%%%%%%%%%%%%%%%%%%%%%%%%%%%%%%%%%%%%%%

\begin{lem}\label{lem:3}
Suppose that $\varphi$ satisfies COM and WP. Let $R^{\ast} \in \mathcal{P}^N$ be such that $R_1^{\ast} = R_2^{\ast-1}$. Then, (i) if $\varphi(R^{\ast}) = R_1^{\ast}$, then $\varphi(R_1,R_2^{\ast}) = R_1$ for all $R_1 \in \mathcal{P}$, and (ii) if $\varphi(R^{\ast}) = R_2^{\ast}$, then $\varphi(R_1^{\ast},R_2) = R_2$ for all $R_2 \in \mathcal{P}$. 
\end{lem}
\begin{proof}
We only prove (i) as the proof of (ii) is analogous. Let $R_1 \in \mathcal{P}$ and ${\succeq} := \varphi(R_1, R_2^{\ast})$. In the sequel, to show $R_1={\succeq}$, we prove the following: ($\ast$) for any $x,y \in X$, $x\mathrel{P_1}y$ implies $x\mathrel{\succ}y$. By WP, the following holds: (1) for all $x,y \in X$, $x\mathrel{P_1}y$ and $x\mathrel{P_2^{\ast}}y$ imply $x\mathrel{\succ}y$. Moreover, by COM, $\varphi(R_1,R_2^{\ast}) \mathrel{\overline{R}_1} \varphi(R_1^{\ast},R_2^{\ast})$ or $\varphi(R_1^{\ast},R_2^{\ast}) \mathrel{\overline{R}_1} \varphi(R_1,R_2^{\ast})$. We show ($\ast$) for each case separately. 
	\begin{description}[leftmargin=1.5em]
	\item[\textbf{Case~1}]: $\varphi(R_1,R_2^{\ast}) \mathrel{\overline{R}_1} \varphi(R_1^{\ast},R_2^{\ast})$ ($\Leftrightarrow {\succeq} \in [R_1, R_1^{\ast}]$)
	
	Since $R_2^{\ast-1} =R_1^{\ast}$, we have ${\succeq} \in [R_1, R_2^{\ast-1}]$. Thus, for any $x,y \in X$, $x\mathrel{P_1}y$ and $x\mathrel{P_2^{\ast-1}}y$ imply $x\mathrel{\succ}y$. Combined with (1), we obtain ($\ast$). 
	\item[\textbf{Case~2}]: $\varphi(R_1^{\ast},R_2^{\ast}) \mathrel{\overline{R}_1} \varphi(R_1,R_2^{\ast})$ ($\Leftrightarrow {R_1^{\ast}} \in [R_1, \succeq]$)
	
	Under the assumption of Case~2, we claim the following: (2) for all $x,y \in X$, $x\mathrel{P_1}y$ implies $x\mathrel{P_1^{\ast}}y$.\footnote{\textit{Proof of (2).} Suppose to the contrary that there exist $x,y \in X$ such that $x\mathrel{P_1}y$ and $y\mathrel{P_1^{\ast}}x$. Since $R_2^{\ast}=R_1^{\ast-1}$, we have $x\mathrel{P_2^{\ast}}y$. Thus, by (1), $x\mathrel{\succ}y$. However, under the assumption of Case~2, betweenness yields $x\mathrel{P_1^{\ast}}y$, a contradiction. This completes the proof of (2).} Since $R_1, R_1^{\ast} \in \mathcal{P}$, (2) yields $R_1=R_1^{\ast}$. Hence, ${\succeq} = \varphi(R_1,R_2^{\ast}) = \varphi(R_1^{\ast},R_2^{\ast}) = R_1^{\ast}$, which establishes~($\ast$). \qedhere
	\end{description}
\end{proof}

%%%%%%%%%%%%%%%%%%%%%%%%%%%%%%%%%%%%%%%%%%%%%%%%%%%%%%%%%%%%%%%%%%%%%%%%%%%%%%%%%%%%%%%%%%%%%%%%%%%%%%%%%%%%%%%%%%%%%%%%%%%%%%%%%%%%%%%%%%%%%%%%%%%%%%%%%%%%%%%%%%%%%%%%

\begin{proof}[Proof of Theorem \ref{thm:1}]
We prove Theorem \ref{thm:1} in two steps. 
\begin{description}[leftmargin=1.5em]
\item[\textbf{Step~1}]: Let $R^{\ast}, R^{\ast\ast} \in \mathcal{P}^N$ be such that $R_1^{\ast}=R_2^{\ast-1}$ and $R_1^{\ast\ast}= R_2^{\ast\ast-1}$. Then, we have $[\varphi(R^{\ast})=R_1^{\ast} \text{ and } \varphi(R^{\ast\ast})=R_1^{\ast\ast}]$ or $[\varphi(R^{\ast})=R_2^{\ast} \text{ and } \varphi(R^{\ast\ast})=R_2^{\ast\ast}]$.

\textit{Proof of Step~1.} 
It suffices to consider adjacent $R_1^{\ast}$ and $R_1^{\ast\ast}$, since any two orderings are connected by a finite sequence of adjacent swaps.\footnote{Two preference relations $R_i$ and $R'_i$ in $\mathcal{P}$ are adjacent \textit{if} there exists $k \in \{1, \ldots, |X|-1\}$ such that $R'_i$ is obtained from $R_i$ by swapping the alternatives in the $k$-th and $(k+1)$-th positions.} Suppose to the contrary that $\varphi(R_1^{\ast},R_2^{\ast})=R_1^{\ast}$ and $\varphi(R_1^{\ast\ast},R_2^{\ast\ast})=R_2^{\ast\ast}$.\footnote{Note that by Lemma~\ref{lem:2}, $\varphi(R^{\ast}) \in \{R_1^{\ast},R_2^{\ast}\}$ and $\varphi(R^{\ast\ast}) \in \{R_1^{\ast\ast},R_2^{\ast\ast}\}$ hold.} By applying Lemma~\ref{lem:3}(i) to the first equality and Lemma~\ref{lem:3}(ii) to the second equality, we obtain $\varphi(R_1^{\ast\ast},R_2^{\ast})=R_1^{\ast\ast}$ and $\varphi(R_1^{\ast\ast},R_2^{\ast})=R_2^{\ast}$. Thus, $R_1^{\ast\ast}=R_2^{\ast}$. On the other hand, since $|X| \geq 3$ and the orderings $R_1^{\ast}$ and $R_1^{\ast\ast}$ are adjacent, ${R_1^{\ast\ast}} \not= {R_1^{\ast-1}}$, a contradiction. 
\end{description}

\begin{description}[leftmargin=1.5em]
\item[\textbf{Step~2}]: Concluding

By Step~1, we may assume, without loss of generality, that $\varphi(R_1,R_2)=R_1$ whenever $R_1=R_2^{-1}$. We show that agent~1 is the dictator of $\varphi$. Let $R \in \mathcal{P}^N$ be arbitrary. Since $\varphi(R_2^{-1},R_2) =R_2^{-1}$, by Lemma~\ref{lem:3}(i), we have $\varphi(R_1,R_2)=R_1$. \qedhere
\end{description}
\end{proof}

%%%%%%%%%%%%%%%%%%%%%%%%%%%%%%%%%%%%%%%%%%%%%%%%%%%%%%%%%%%%%%%%%%%%%%%%%%%%%%%%%%%%%%%%%%%%%%%%%%%%%%%%%%%%%%%%%%%%%%%%%%%%%%%%%%%%%%%%%%%%%%%%%%%%%%%%%%%%%%%%%%%%%%%%

%%%%%%%%%%%%%%%%%%%%%%%%%%%%%%%%%%%%%%%%%%%%%%%%%%%%%%%%%%%%%%%%%%%%%%%%%%%%%%%%%%%%%%%%%%%%%%%%%%%%%%%%%%%%%%%%%%%%%%%%%%%%%%%%%%%%%%%%%%%%%%%%%%%%%%%%%%%%%%%%%%%%%%%%%%%%%%%%%%%%%%%%%%%%%%%%%%%%%%%%%%%%%%%%%%%%%%%%%%%%%%%%%%%%%%%%%%%%%%%%%%%%%%%%%%%%%%%%%%%%%%%%%%%%%%%%%%%%%%%%%%%%%%%%%%%%%%%%%%%%%%%%%%%%%%%%%%%%%%%%%%%%%%%%%%%%%%%%%%%%%%%%%%%%%%%%%%%%%%%%%%%%%%%%%%%%%%%%%%%%%%%%%%%%%%%%%%%%%%%%%%%%%%%%%%%%%%%%%%%%%%%%%%%%%%%%%%%%%%%%%%%%%%%%%%%%%%%%%%%%%%%%%%%%%%%%%%%%%%%%%%%%%%%%%%%%%%%%%%%%%%%%%%%%%%%%%%%%%%%%%%%%%%%%%%%%%%%%%%%%%%%%%%%%%%%%%%%%%%%%%%%%%%%%%%%%%%%%%%%%%%%%%%%%%%%%%%%%%%%%%%%%%%%%%%%%%%%%%%%%%%%%%%%%%%%%%%%%%%%%%%%%%%%%%%%%%%%%%%%%%%%%%%%%%%%%%%%%%%%%%%%%%%%%%%%%%%%%%%%%%%%%%%%%%%%%%%%%%%%%%%%%%%%%%%%%%%%%%%%%%%%%%%%%%%%%%%%%%%%%%%%%%%%%%%%%%%%%%%%%%%%%%%%%%%%%%%%%%%%%%%%%%%%%%%%%%%%%%%%%%%%%%%%%%%%%%%%%%%%%%%%%%%%%%%%%%%%%%%%%%%%%%%%%%%%%%%%%%%%%%%%%%%%%%%%%%%%%%%%%%%%%%%%%%%%%%%%%%%%%%%%%%%%%%%%%%%%%%%%%%%%%%%%%%%%%%%%%%%%%%%%%%%%%%%%%%%%%%%%%%%%%%%%%%%%%%%%%%%%%%%%%%%%%%%%%%%%%%%%%%%%%%%%%%%%%%%%%%%%%%%%%%%%%%%%%%%%%%%%%%%%%%%%%%%%%%%%%%%%%%%%%%%%%%%%%%%%%%%%%%%%%%%%%%%%%%%%%%%%%%%%%%%%%%%%%%%%%%%%%%%%%%%%%%%%%%%%%%%%%%%%%%%%%%%%%%%%%%%%%%%%%%%%%%%%%%%%%%%%%%%%%%%%%%%%%%%%%%%%%%%%%%%%%%%%%%%%%%%%%%%%%%%%%%%%%%%%%%%%%%%%%%%%%%%%%%%%%%%%%%%%%%%%%%%%%%%%%%%%%%%%%%%%%%%%%%%%%%%%%%%%%%%%%%%%%%%%%%%%%%%%%%%%%%%%%%%%%%%%%%%%%%%%%%%%%%%%%%%%%%%%%%%%%%%%%%%%%%%%%%%%%%%%%%%%%%%%%%%%%%%%%%%%%

\section*{Appendix B: Comparison with other relational axioms} 
\makeatletter
\def\@currentlabel{B}
\makeatother
\label{subsection:appendixB}

%%%%%%%%%%%%%%%%%%%%%%%%%%%%%%%%%%%%%%%%%%%%%%%%%%%%%%%%%%%%%%%%%%%%%%%%%%%%%%%%%%%%%%%%%%%%%%%%%%%%%%%%%%%%%%%%%%%%%%%%%%%%%%%%%%%%%%%%%%%%%%%%%%%%%%%%%%%%%%%%%%%%%%%%

In Appendix~B, we compare COM with \textit{independence of irrelevant alternatives}, \textit{strategy-proofness} and \textit{bounded response}. \medskip

\noindent\textbf{Independence of irrelevant alternatives (IIA)} \citep{arrow:63}: 
For any $R,R'\in\mathcal P^N$ and $x,y\in X$, if $R_i|_{\{x,y\}}=R_i'|_{\{x,y\}}$ for all $i\in N$, then $\varphi(R)|_{\{x,y\}} =\varphi(R')|_{\{x,y\}}$.

\begin{fact}\label{fact:1}
If $|X|=3$, IIA is stronger than COM. If $|X| \geq 4$, IIA and COM are independent. 
\end{fact}
\begin{proof}
The result follows from Proposition~1(i), (iii), and Proposition~2 in \citet{anno:26}.
\end{proof}

%%%%%%%%%%%%%%%%%%%%%%%%%%%%%%%%%%%%%%%%%%%%%%%%%%%%%%%%%%%%%%%%%%%%%%%%%%%%%%%%%%%%%%%%%%%%%%%%%%%%%%%%%%%%%%%%%%%%%%%%%%%%%%%%%%%%%%%%%%%%%%%%%%%%%%%%%%%%%%%%%%%%%%%%

\medskip
\noindent
\textbf{Strategy-proofness (SP)} \citep{bossert/sprumont:14}: For any $R\in\mathcal{P}^N$ and $i\in N$, there exists no $R_i'\in\mathcal{P}$ such that $\varphi(R_i',R_{-i}) \mathrel{\overline P_i}\varphi(R)$, where $\overline P_i$ is the asymmetric part of $\overline R_i$.

\begin{fact}\label{fact:2}
SP and COM are independent. 
\end{fact}
\begin{proof}
Many SP and non-dictatorial SWFs studied by \citet{bossert/sprumont:14} satisfy U, and hence violate COM by Theorem~\ref{thm:1}. Conversely, inverse dictatorship, $\varphi(R)=R_i^{-1}$ for a fixed $i\in N$, satisfies COM but violates SP.
\end{proof}

%%%%%%%%%%%%%%%%%%%%%%%%%%%%%%%%%%%%%%%%%%%%%%%%%%%%%%%%%%%%%%%%%%%%%%%%%%%%%%%%%%%%%%%%%%%%%%%%%%%%%%%%%%%%%%%%%%%%%%%%%%%%%%%%%%%%%%%%%%%%%%%%%%%%%%%%%%%%%%%%%%%%%%%%

\medskip
\noindent
\textbf{Bounded response (BR)} \citep{sato:15}: For any $i\in N$,  adjacent $R_i,R_i'\in\mathcal{P}$ and $R_{-i}\in\mathcal{P}^{N\setminus\{i\}}$, $\varphi(R_i,R_{-i})$ and $\varphi(R_i',R_{-i})$ are identical or adjacent.

\begin{fact}\label{fact:3}
BR and COM are independent. 
\end{fact}
\begin{proof}
For $X=\{x,y,z\}$, let $\varphi^B$ select the clockwise successor of $R_1$ in Figure~\ref{fig:1}. It satisfies BR but violates COM. For larger $X$, apply this rule to $R_1|_{\{x,y,z\}}$, placing all remaining alternatives below $x,y,z$ in a fixed order.

Next, fix $R_1^{*}\in\mathcal{P}$ and define $\varphi(R)=R_1^{-1}$ if $R_1\in\{R_1^{*},(R_1^{*})^{-1}\}$, and $\varphi(R)=R_1$ otherwise \citep[Proposition~2]{anno:26}. This satisfies COM but violates BR. 
\end{proof}

%%%%%%%%%%%%%%%%%%%%%%%%%%%%%%%%%%%%%%%%%%%%%%%%%%%%%%%%%%%%%%%%%%%%%%%%%%%%%%%%%%%%%%%%%%%%%%%%%%%%%%%%%%%%%%%%%%%%%%%%%%%%%%%%%%%%%%%%%%%%%%%%%%%%%%%%%%%%%%%%%%%%%%%%

\section*{Appendix C: A non-dictatorial SWF satisfying COM and U when $n=3$ and $|X|=3$}
\makeatletter
\def\@currentlabel{C}
\makeatother
\label{subsection:appendixC}

The set of target orderings $\mathcal{T}$ consists of three orderings in the upper-half of Figure~\ref{fig:1}, i.e., $\mathcal{T}:=\{R^1,R^2,R^3\}=\{xyz,xzy,yxz\}$. Note that $R^2$, $R^1$ and $R^3$ have consecutive positions in Figure~\ref{fig:1}. Given $R \in \mathcal{P}^N$ with $|\{R_1,R_2,R_3\}|=2$, let the minority preference be $m(R)$. 

Define an SWF $\varphi$ as follows: for each $R \in \mathcal{P}^N$, 
\[
\varphi(R) = \begin{cases}
R_1 & \text{ if } |\{ R_1, R_2, R_3\}| =1, \\
m(R) & \text{ if } |\{ R_1, R_2, R_3\}| =2 \text{ and } m(R) \in \mathcal{T}, \\
m(R)^{-1} & \text{ if } |\{ R_1, R_2, R_3\}| =2 \text{ and } m(R) \not\in \mathcal{T}, \text{ and } \\
xyz & \text{ o.w. }
\end{cases}\]

\begin{fact}
The SWF $\varphi$ defined above satisfies COM and U. Moreover, it is non-dictatorial. 
\end{fact}
\begin{proof}
By definition, $\varphi$ satisfies U. It is non-dictatorial as $\varphi(xyz, xyz, zxy) = \varphi(R^1, R^1, R^5) = R^3 = yxz$. Finally, we show that $\varphi$ satisfies COM. By anonymity of $\varphi$, it suffices to consider agent~1's deviations. Let $R_1, R'_1, R_2$, and $R_3 \in \mathcal{P}$ be arbitrary. We prove that $\varphi(R)$ and $\varphi(R'_1, R_2, R_3)$ are comparable at $R_1$. \medskip

\noindent \textbf{Case~1}: Assume that $R_2=R_3$. If $R_1 \in \mathcal{T} \cup \{R_2\}$, then $\varphi(R)=R_1$, while if $R_1 \not\in \mathcal{T} \cup \{R_2\}$, then $\varphi(R)=R_1^{-1}$. In either case, the outcome is comparable with every other outcome under $\overline R_1$.

\medskip
\noindent \textbf{Case~2}: Assume that $R_2 \not= R_3$. Note that $\varphi(R)$ and $\varphi(R'_1,R_2,R_3)$ belong to $\mathcal{T}$.\footnote{If $R_1 \not\in \{R_2,R_3\}$, then $\varphi(R)=xyz \in \mathcal{T}$. If $R_1 \in \{R_2,R_3\}$, then $m(R)\in \{R_2,R_3\}$. Thus, $\varphi(R)$ is the unique element of $\{m(R),m(R)^{-1}\}\cap\mathcal{T}$. The case with $R'_1$ is analogous.} Suppose to the contrary that $\varphi(R)$ and $\varphi(R'_1,R_2,R_3)$ are incomparable at $R_1$. Without loss of generality, we assume that $\varphi(R)=R^2$, $\varphi(R'_1,R_2,R_3)=R^3$, and $R_1 \in \{R^1,R^6\}$.\footnote{The symmetric case with $\varphi(R)=R^3$, $\varphi(R'_1,R_2,R_3)=R^2$ and $R_1 \in \{R^1,R^6\}$ is proved analogously.} Since $\varphi(R)=R^2$ and $R_1 \in \{R^1,R^6\}$, we have $R_1 \in \{R_2,R_3\}$ and $m(R) \in \{R^2,R^4\}$. Thus, one of $R_2$ and $R_3$ belongs to $\{R^1,R^6\}$, and the other to $\{R^2,R^4\}$. Consequently, $\varphi(R_1',R_2,R_3)\in\{R^1,R^2\}$, a contradiction.
\end{proof}

Note that $\varphi(yzx, zxy, zyx) (= \varphi(R^4, R^5, R^6)) = xyz$, although every agent prefers $z$ to $x$. Thus, this SWF violates WP.

%%%%%%%%%%%%%%%%%%%%%%%%%%%%%%%%%%%%%%%%%%%%%%%%%%%%%%%%%%%%%%%%%%%%%%%%%%%%%%%%%%%%%%%%%%%%%%%%%%%%%%%%%%%%%%%%%%%%%%%%%%%%%%%%%%%%%%%%%%%%%%%%%%%%%%%%%%%%%%%%%%%%%%%%

%%%%%%%%%%%%%%%%%%%%%%%%%%%%%%%%%%%%%%%%%%%%%%%%%%%%%%%%%%%%%%%%%%%%%%%%%%%%%%%%%%%%%%%%%%%%%%%%%%%%%%%%%%%%%%%%%%%%%%%

\noindent\textbf{Declaration of generative AI and AI-assisted technologies in the manuscript preparation process}

During the preparation of this work, the author used ChatGPT (OpenAI) in order to improve the language and assist in checking proofs. After using this tool, the author reviewed and edited the content as needed and takes full responsibility for the content of the publication.

%%%%%%%%%%%%%%%%%%%%%%%%%%%%%%%%%%%%%%%%%%%%%%%%%%%%%%%%%%%%%%%%%%%%%%%%%%%%%%%%%%%%%%%%%%%%%%%%%%%%%%%%%%%%%%%%%%%%%%%%%%%%%%%%%%%%%%%%%%%%%%%%%%%%%%%%%%%%%%%%%%%%%%%%%%%%%%%%%%%%%%%%%%%%%%%%%%%%%%%%%%%%%%%%%%%%%%%%%%%%%%%%%%%%%%%%%%%%%%%%%%%%%%%%%%%%%%%%%%%%%%%%%%%%%%%%%%%%%%%%%%%%%%%%%%%%%%%%%%%%%%%%%%%%%%%%%%%%%%%%%%%%%%%%%%%%%%%%%%%%%%%%%%%%%%%%%%%%%%%%%%%%%%%%%%%%%%%%%%%%%%%%%%%%%%%%%%%%%%%%%%%%%%%%%%%%%%%%%%%%%%%%%%%%%%%%%%%%%%%%%%%%%%%%%%%%%%%%%%%%%%%%%%%%%%%%%%%%%%%%%%%%%%%%%%%%%%%%%%%%%%%%%%%%%%%%%%%%%%%%%%%%%%%%%%%%%%%%%%%%%%%%%%%%%%%%%%%%%%%%%%%%%%%%%%%%%%%%%%%%%%%%%%%%%%%%%%%%%%%%%%%%%%%%%%%%%%%%%%%%%%%%%%%%%%%%%%%%%%%%%%%%%%%%%%%%%%%%%%%%%%%%%%%%%%%%%%%%%%%%%%%%%%%%%%%%%%%%%%%%%%%%%%%%%%%%%%%%%%%%%%%%%%%%%%%%%%%%%%%%%%%%%%%%%%%%%%%%%%%%%%%%%%%%%%%%%%%%%%%%%%%%%%%%%%%%%%%%%%%%%%%%%%%%%%%%%%%%%%%%%%%%%%%%%%%%%%%%%%%%%%%%%%%%%%%%%%%%%%%%%%%%%%%%%%%%%%%%%%%%%%%%%%%%%%%%%%%%%%%%%%%%%%%%%%%%%%%%%%%%%%%%%%%%%%%%%%%%%%%%%%%%%%%%%%%%%%%%%%%%%%%%%%%%%%%%%%%%%%%%%%%%%%%%%%%%%%%%%%%%%%%%%%%%%%%%%%%%%%%%%%%%%%%%%%%%%%%%%%%%%%%%%%%%%%%%%%%%%%%%%%%%%%%%%%%%%%%%%%%%%%%%%%%%%%%%%%%%%%%%%%%%%%%%%%%%%%%%%%%%%%%%%%%%%%%%%%%%%%%%%%%%%%%%%%%%%%%%%%%%%%%%%%%%%%%%%%%%%%%%%%%%%%%%%%%%%%%%%%%%%%%%%%%%%%%%%%%%%%%%%%%%%%%%%%%%%%%%%%%%%%%%%%%%%%%%%%%%%%%%%%%%%%%%%%%%%%%%%%%%%%%%%%%%%%%%%%%%%%%%%%%%%%%%%%%%%%%%%%%%%%%%%%%%%%%%%%%%%%%%%%%%%%%%%%%%%%%%%%%%%%%%%%%%%%%%%%%%%%%%%%%%%%%%%%%%%%%%%%%%%%%%%%%%%%%%%%%%%%%%%%%%%%%%

\bibliographystyle{econometrica}
\bibliography{bib-comparability}

\end{document}